\documentclass[referee]{raa}            % referee version: for submission

\usepackage{graphicx,times}             %for PS/EPS graphics inclusion, new
\usepackage{natbib}
\usepackage{amssymb,amsmath}
\bibpunct{(}{)}{;}{a}{}{,}

\usepackage[pagebackref=true]{hyperref}

\begin{document}

  \title{Astrometric Analysis of Observations of Near-Earth Asteroid 2025~FA22 During its Earth Close Approach
}
%   \subtitle{I. Place Your Subtitle Here}

   \volnopage{Vol.0 (202x) No.0, 000--000}      %%preserved for Editor. DOn't remove!
   \setcounter{page}{1}          %%starting page, preserved for Editor. DOn't remove!

   \author{Nadiia~Maigurova 
      \inst{1}
   \and Anton~Pomazan
      \inst{2,*} \footnotetext{ID: https:/orcid.org/0000-0001-5426-2397}
      \footnotetext{$*$Corresponding Author.}
   \and I.~Kulyk
      \inst{1}
   \and L.~Bondarchuk
      \inst{1}
   \and Yu.~Protsyuk
      \inst{1}
   \and Ya.~Romanyuk
      \inst{1}
   }

   \institute{Main Astronomical Observatory of National Academy of Sciences of Ukraine, Kyiv 03143, Ukraine;\\
%% Please give the E-mail address of the author, to whom future correspondence
%% requests will be sent.
        \and
             Shanghai Astronomical Observatory, Chinese Academy of Sciences, Shanghai 200030, China; {\it antpomaz@shao.ac.cn}\\
\vs\no
   {\small Received 202x month day; accepted 202x month day}}

\abstract{
This paper presents the results of an astrometric analysis of observations of the Apollo-group near-Earth asteroid 2025~FA22 during its close approach to Earth in September 2025. As part of the 7th International Asteroid Warning Network (IAWN) observational campaign, the authors obtained 139 own topocentric astrometric positions of the asteroid from observations carried out at four sites: Mykolaiv Astronomical Observatory (code 089), Kyiv Comet Station (585), and Shanghai Astronomical Observatory (SHAO) stations in Chile (X08) and Lishan (O85). The part of observations, particularly during the maximum angular velocity of the object, was obtained with Rotating drift-scan (RDS) CCD technique. The average precision of our observations, weighted by the number of measurements from each site, was $0.14^{\prime\prime}$ in right ascension (RA) and $0.15^{\prime\prime}$ in declination (Dec).\\
Based on the complete Minor Planet Center (MPC) dataset (3,326 observations from 133 stations covering an observational arc from 2012 to 2025), the distribution of $(O-C)$ residuals relative to the JPL orbit solution was analyzed both in equatorial coordinates and in a frame aligned with the object's apparent motion (along-track, AT; cross-track, CT). The residual distribution was found to be significantly non-Gaussian, exhibiting high skewness and kurtosis. The RA component deviates more strongly from a normal distribution than Dec, which is likely attributable to the projection geometry of the asteroid's rapid apparent motion onto equatorial coordinates during the close encounter.\\
Timing offsets were assessed for stations observing the asteroid during the close approach when its angular rate was high ($>60^{\prime\prime}/\mathrm{min}$). The derived timing offsets spanning a range from $-2.6$ to $+0.5$~s, with more than eighty percent are negative. The timing offset $\mathrm{d}T$ for two of our observing sites was minimal: $-0.11 \pm 0.04$~s for 089 and $0.00 \pm 0.02$~s for X08. This result supports the assumption that a substantial fraction of the detected timing errors is attributable to hardware latencies and systematic effects in the recording of observation epochs.
\keywords{astrometry -- minor planets, asteroids: individual (2025~FA22) -- methods: observational -- techniques: image processing}
}

   \authorrunning{N. Maigurova et al.}            %author_head in even pages
   \titlerunning{Astrometric Analysis of 2025~FA22}  % title_head in odd pages

   \maketitle
%% The author head (on even pages) and the title head (on odd pages) will be
%% automatically extracted from \author{} and \title{}. Whenever the title is too long,
%% you will be asked to supply a shorter one by inserting either \authorrunning{} or
%% \titlerunning{} before \maketitle. Anyway, you can specify your own heads.
%%
%%
%% Note: In the following text body of your manuscript, please note several differences from
%%       other major journals:
%% (1) \subsection{Please Capitalize the First Letter of Each Notional Word in Subsection Title}
%% (2) Please Capitalize the First Letter of Each Notional Word in all tables' captions

%
%________________________________________________ sections below
%
\section{Introduction}           %% first-level sections will be auto-capitalized
\label{sect:intro}

Near-Earth Objects (NEOs) constitute a distinct class of small Solar System bodies comprising asteroids (NEAs) and comets (NECs), with asteroids accounting for approximately 99\% of the known NEO population.\footnote{NASA, Asteroid Redirect Mission: Mission Formulation Review, Numbers of Near-Earth Asteroids (NEAs), 2013, \url{https://www.nasa.gov/wp-content/uploads/2015/04/observation-campaign-study-chodas-tagged.pdf} (accessed October 21, 2026).} As of 2026, the Minor Planet Center (MPC) database contains records for more than 40\,000 discovered NEOs.\footnote{Minor Planet Center (MPC), \url{https://minorplanetcenter.net/} (accessed October 21, 2026).} Within this population, asteroids are classified as Potentially Hazardous Asteroids (PHAs) if their orbit has an Earth Minimum Orbit Intersection Distance (MOID) of $\le 0.05\,\mathrm{au}$ and an absolute magnitude of $H \le 22.0\,\mathrm{mag}$, which corresponds roughly to diameters larger than $140\,\mathrm{m}$ assuming an average geometric albedo of 14\%.\footnote{NASA/JPL Center for Near Earth Object Studies (CNEOS), Potentially Hazardous Asteroid (PHA), \url{https://cneos.jpl.nasa.gov/glossary/PHA.html} (accessed October 21, 2026).} Because the MOID represents solely the minimum geometric distance between two unperturbed Keplerian orbits and does not incorporate the temporal phasing of the bodies along their paths, the actual close-approach distance during a given encounter can differ substantially from the MOID value.\footnote{NASA/JPL, 2006 Near-Earth Object Survey and Deflection Study, JPL Publication 16-11, \url{https://ntrs.nasa.gov/api/citations/20170008014/downloads/20170008014.pdf} (accessed October 21, 2026).}

\begin{figure}
   \centering
   \includegraphics[width=0.6\textwidth]{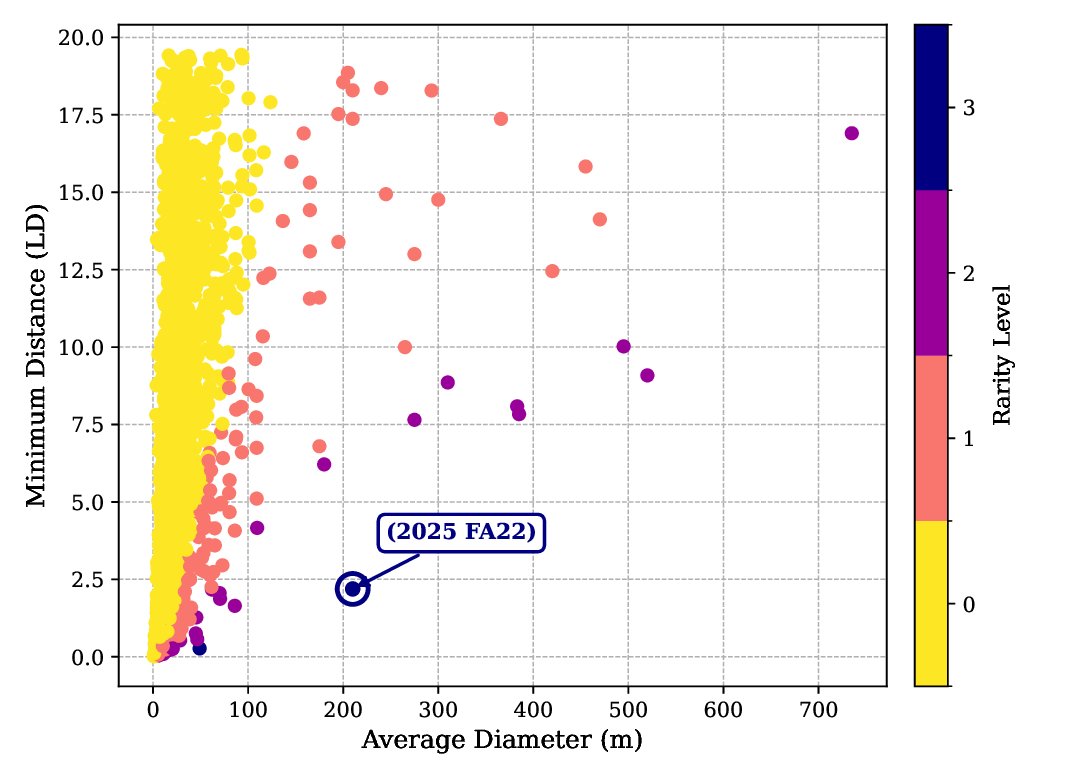}
   \caption{Distribution of 1,905 near-Earth asteroid (NEA) close-approach events predicted between May 2025 and May 2026 with minimum geocentric distances $< 0.05\,\mathrm{au}$ ($\approx 19.5\,\mathrm{LD}$) as a function of estimated asteroid diameter and minimum approach distance in lunar distances (LD; $1\,\mathrm{LD} \approx 384\,400\,\mathrm{km}$). The discrete color bar denotes the close-approach rarity level $R \in \{0, 1, 2, 3\}$ based on the metric by~\cite{Farnocchia+Chodas+2021}. The campaign target, asteroid 2025~FA22, is highlighted by the callout ($D \approx 210\,\mathrm{m}$, $d_{\min} \approx 2.2\,\mathrm{LD}$, $R = 3$).}
   \label{Fig1}
   \end{figure}

A significant number of close encounters between NEAs and our planet are predicted each year at varying flyby distances. To quantify the statistical exceptionality of such events, \cite{Farnocchia+Chodas+2021} introduced the close-approach rarity parameter $R$. Conceptualized similarly to the Richter scale, $R$ is a logarithmic index that accounts for both the asteroid's size (absolute magnitude) and the minimum approach distance. From the Center for Near-Earth Object Studies\footnote{NASA/JPL CNEOS, NEO Earth Close Approaches, \url{https://cneos.jpl.nasa.gov/ca/}} (CNEOS/JPL) database of computed close approaches, all events occurring between May 2025 and May 2026 with a minimum geocentric distance of less than $0.05\,\mathrm{au}$ were selected, yielding a total of 1\,905 encounters. The distribution of these encounters with respect to approach distance and asteroid size is shown in Figure~\ref{Fig1}; the vast majority represent small meter-scale bodies. An evaluation based on the rarity parameter indicates that 91\% of these events have $R = 0$ (occurring on average about once per day), 7\% have $R = 1$ (about once per month), and 1.2\% have $R = 2$ (about once per year). Over this one-year interval, calculations reveal only two encounters reaching $R = 3$ - namely, those of asteroids 2025~FA22 and 2025~RM1. An index of $R = 3$ corresponds to events occurring roughly once per decade. Preliminary estimates placed the effective diameter of 2025~FA22 between 130 and 290~m, which, in conjunction with its orbital elements, immediately classified it as a PHA.

%%%%%%%%%%%%%%%%%%%%%%%%%%%%%%%%%%%%%%%%%%%%%%%%%%%%%%%%%%%%%%
%%     Examples for figures using graphicx for LaTeX 2e
%%               -- our recommended way for embodying graphics
%%%%%%%%%%%%%%%%%%%%%%%%%%%%%%%%%%%%%%%%%%%%%%%%%%%%%%%%%%%%%%
%
%      A figure as large as the width of the column
%-------------------------------------------------------------

Asteroid 2025~FA22, belonging to the dynamical Apollo group, was discovered on 29 March 2025.\footnote{Minor Planet Center, MPEC 2025-G41: 2025 FA22, 2025, \url{https://www.minorplanetcenter.net/mpec/K25/K25G41.html} (accessed October 21, 2026).} In April 2025, follow-up astrometric observations temporarily led the object to reach Level~1 on the Torino Scale due to a non-zero probability of Earth impact in September 2089, estimated by NASA/JPL at approximately $10^{-5}$.\footnote{NASA/JPL, Goldstone Radar Observations Planning: 2025 FA22, 2025 RL2, 1998 FW4, 2022 SW12, and 2025 PJ1, 2025, \url{https://echo.jpl.nasa.gov/asteroids/2025fa22.2025.goldstone.planning.html} (accessed October 21, 2026)}\footnote{NASA, Lessons Learned, 2025, \url{https://ntrs.nasa.gov/api/citations/20250006886/downloads/2025-05\%20Lessons\%20Learned\%202024\%20YR4.pdf} (accessed October 21, 2026).} Subsequent observations extended the observed orbital arc, refined the orbit solution, and safely ruled out the impact scenario.

For the 7th international observational campaign organized by the International Asteroid Warning Network (IAWN), asteroid 2025~FA22 was selected as the primary target. At the start of the exercise, the object had the formal status of a former virtual impactor. For operational purposes of the planetary defense exercise, it was designated as a simulated active virtual impactor with a hypothetical Earth collision on 19 September 2089.\footnote{International Asteroid Warning Network (IAWN), 2025 FA22 IAWN Campaign, 2025, \url{https://iawn.astro.umd.edu/obscamp/2025FA22/index.shtml} (accessed October 21, 2026).} Special priority was assigned to obtaining astrometric data during its closest approach on 16--18 September 2025, when astrometric measurements offered the greatest leverage for orbital refinement through planetary gravitational perturbations. On the other hand, the asteroid's high apparent angular velocity presented a considerable challenge for high-precision astrometric measurements. Although an actual impact hazard had already been eliminated, the on-sky positional uncertainty of the asteroid during close approach was expected to reach nearly $50^{\prime\prime}$ (IAWN Campaign Organizers, planning teleconference, 2025). According to ephemeris generated by the NASA/JPL HORIZONS system,\footnote{JPL Solar System Dynamics, Horizons System, NASA Jet Propulsion Laboratory, \url{https://ssd.jpl.nasa.gov/horizons/} (accessed October 21, 2026).} the asteroid was predicted to peak at an apparent brightness of $V \approx 13\,\mathrm{mag}$ during the flyby, rendering it accessible to small- and medium-aperture telescopes worldwide.

The exceptional nature of this close encounter and observing geometry allowed us to participate in the campaign and perform astrometric and photometric observations of 2025~FA22 at the available facilities. The acquired positional and photometric data were promptly submitted to the IAWN database for light curve inversion, physical characterization, and impact-consequence modeling (\textit{in prep.}). In this paper, we present a detailed astrometric accuracy analysis of our observations alongside the complete observational record available in the MPC database. Special emphasis is placed on characterizing the distribution of astrometric $(O-C)$ residuals and evaluating their dependency on the object's apparent angular rate.

%% Authors can give a citation as 'Michel et al. 1992'.
%% You may also use \cite, \citep and \citet for citation, and use Table~1 or Figure~1
%% and so forth. Using \ref and \label for cross-references of Tables/Figures
%% is a good way in adjusting/adding/removing text, tables or figures.

\section{Observations}
\label{sec:observations}

The international IAWN observational campaign lasted from 16 September to 30 October 2025. Our observations of asteroid 2025~FA22 were carried out over eight nights between 18 and 26 September 2025 using four small-aperture telescopes situated at different geographic locations. After 26 September, the asteroid faded to an apparent brightness that precluded acquiring astrometric and photometric data of acceptable quality with the available telescopes; consequently, no further observations were conducted. The main characteristics of the instruments employed are summarized in Table~\ref{tab:telescopes}.

\begin{table}[htbp]
\centering
\caption{Characteristics of Telescopes and Cameras Used for Observations}
\label{tab:telescopes}
\begin{tabular}{lccccccr}
\hline\hline
\noalign{\smallskip}
Observatory / Station & MPC Code & $D$ & $F$ & Camera & FOV & Scale & Filter \\
 & & (mm) & (mm) & & & ($^{\prime\prime}$/px) & \\
\noalign{\smallskip}
\hline
\noalign{\smallskip}
Mykolaiv Observatory & 089 & 300 & 1500 & CCD Alta U9000 & $83^{\prime} \times 83^{\prime}$ & 1.63 & Clear \\
Lishan Observatory   & O85 & 500 & 3445 & CCD Alta U9000 & $37^{\prime} \times 37^{\prime}$ & 0.72 & Clear \\
Kyiv Comet Station   & 585 & 350 & 3840 & SBIG ST-8      & $12^{\prime} \times 8^{\prime}$  & $1.41^{*}$ & B, V, R \\
SHAO Chile Station   & X08 & 450 & 2930 & CMOS QHY4040   & $43^{\prime} \times 44^{\prime}$ & 0.63 & Clear \\
\noalign{\smallskip}
\hline
\end{tabular}
\begin{flushleft}
\footnotesize
$^{*}$ In $3 \times 3$ pixel binning mode.
\end{flushleft}
\end{table}

\begin{figure}[htbp]
    \centering
    \begin{subfigure}[t]{0.48\textwidth}
        \centering
        \includegraphics[width=\textwidth]{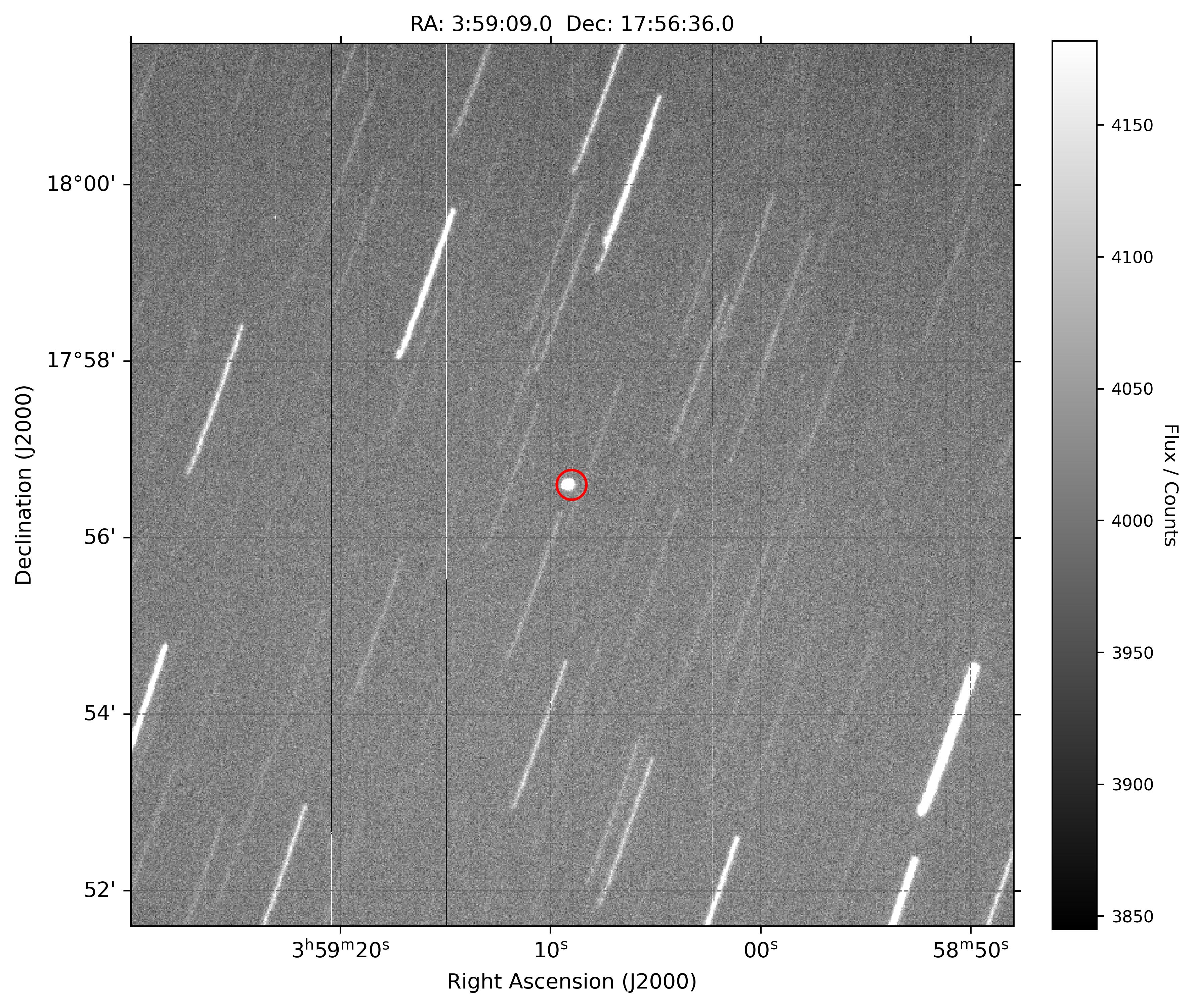}      % replace with your file name
        \caption{}
        \label{fig:fig2_rds}
    \end{subfigure}
    \hfill
    \begin{subfigure}[t]{0.48\textwidth}
        \centering
        \includegraphics[width=\textwidth]{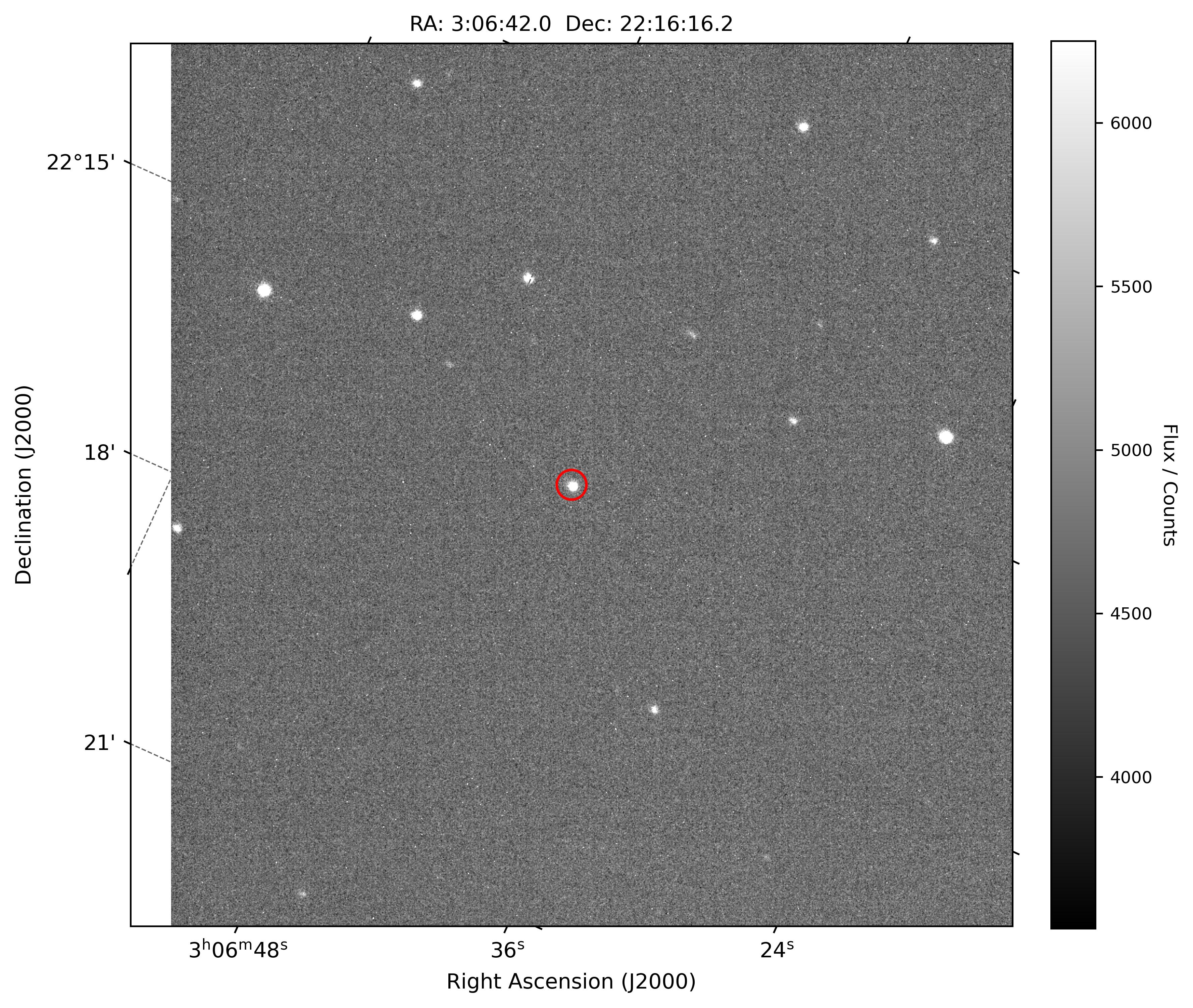}     % replace with your file name
        \caption{}
        \label{fig:fig2_stare}
    \end{subfigure}
    \caption{Images of asteroid 2025~FA22 obtained in different observational modes: \textbf{(a)} RDS CCD technique at Mykolaiv Astronomical Observatory on 18 September 2025 (apparent angular rate $\approx 103.0^{\prime\prime}/\mathrm{min}$, exposure time $120\,\mathrm{s}$); and \textbf{(b)} sidereal staring mode with a CMOS detector at the SHAO Chile Station on 19 September 2025 (apparent angular rate $\approx 71.0^{\prime\prime}/\mathrm{min}$, exposure time $2\,\mathrm{s}$).}
    \label{fig:sample_images}
\end{figure}

Throughout the observing window, the asteroid's apparent angular rate varied from $103.9^{\prime\prime}/\mathrm{min}$ on 18 September to $2.7^{\prime\prime}/\mathrm{min}$ on 25 September. Therefore, the observational technique was tailored according to the object's motion and the instrumental capabilities of each site. During 18--20 September, shortly after the closest approach to Earth, when the angular velocity remained high, the Rotating drift-scan (RDS) CCD technique was applied at Mykolaiv and Lishan telescopes, enabling point-like images of the fast-moving objects~\citep{Sybiryakova+2015, Pomazan+2021}. At the station in Chile, owing to high atmospheric transparency and detector sensitivity, an adequate signal-to-noise ratio (SNR) was achieved with short 2-s exposures, which yielded unstreaked images of the asteroid. Observations on 22 and 25 September in Kyiv were performed in conventional sidereal tracking mode with exposure times of 30 and 60~s, respectively. Exposure times were chosen as a trade-off between achieving an adequate SNR and mitigating trailing losses, ensuring that the object's displacement during an exposure did not exceed $1\,\mathrm{FWHM}$. Representative sample images of the asteroid acquired using these different techniques are shown in Figure~\ref{fig:sample_images}.

\section{Astrometric Analysis}
\label{sect:astrometry}

Astrometric reduction was performed using the \textit{Gaia}~DR3 reference catalog~\citep{Gaia+Collaboration+2023}, yielding 139 topocentric astrometric positions of asteroid 2025~FA22. For conventional sidereal tracking mode, image processing was carried out using \textsc{Astrometrica}\footnote{Astrometrica Software (version 4.16.4.468), \url{https://www.astrometrica.at/download.html}}, which supports the modern IAU ADES data format. Data collected via the RDS CCD technique were reduced using dedicated original pipeline developed in Python. The reduction results for the individual observational series are summarized in Table~\ref{tab:series_data}.

\begin{table}[htbp]
\centering
\caption{Characteristics of the Acquired Observational Data and Individual Astrometric Residuals}
\label{tab:series_data}
\begin{tabular}{lccccccccr}
\hline\hline
\noalign{\smallskip}
Site & Date & $N$ & App. Rate & \multicolumn{2}{c}{$(O-C) \pm \mathrm{RMS}$ ($^{\prime\prime}$)} & Method$^{*}$ & Exp. & $V_{\mathrm{eph}}$ \\
\cline{5-6}
\noalign{\smallskip}
 & (2025-09) & & ($^{\prime\prime}$/min) & RA ($\alpha\cos\delta$) & Dec ($\delta$) & & (s) & (mag) \\
\noalign{\smallskip}
\hline
\noalign{\smallskip}
089 & 18 & 35$^{**}$ & 103.9 & $-0.21 \pm 0.25$ & $+0.05 \pm 0.24$ & DS & 120 & 13.1 \\
    & 20 &  7 &  18.5 & $+0.09 \pm 0.07$ & $-0.02 \pm 0.10$ & DS & 120 & 14.3 \\
    & 21 & 11 &  10.4 & $+0.08 \pm 0.09$ & $+0.01 \pm 0.10$ & DS & 120 & 14.8 \\
    & 22 &  9 &   6.8 & $+0.04 \pm 0.11$ & $-0.06 \pm 0.19$ & DS & 120 & 15.3 \\
    & 23 &  8 &   4.8 & $-0.09 \pm 0.13$ & $+0.01 \pm 0.10$ & DS & 120 & 15.7 \\
\noalign{\smallskip}
585 & 22 & 16 &   6.5 & $-0.03 \pm 0.16$ & $-0.03 \pm 0.10$ & FR &  30 & 15.3 \\
    & 25 & 10 &   2.7 & $+0.06 \pm 0.24$ & $+0.01 \pm 0.06$ & FR &  60 & 16.2 \\
\noalign{\smallskip}
O85 & 23 &  5 &   5.3 & $-0.03 \pm 0.11$ & $-0.01 \pm 0.09$ & DS &  75 & 15.6 \\
    & 24 &  6 &   3.7 & $-0.15 \pm 0.12$ & $+0.00 \pm 0.15$ & DS &  75 & 16.0 \\
\noalign{\smallskip}
X08 & 19 & 16 &  71.0 & $-0.00 \pm 0.11$ & $-0.02 \pm 0.07$ & FR &   2 & 13.3 \\
    & 20 & 14 &  29.5 & $+0.15 \pm 0.13$ & $+0.02 \pm 0.27$ & FR &   2 & 13.9 \\
\noalign{\smallskip}
\hline
\end{tabular}
\begin{flushleft}
\footnotesize
$^{*}$ DS: RDS CCD technique; FR: sidereal tracking mode.\\
$^{**}$ Two positions were excluded from the analysis as gross outliers.
\end{flushleft}
\end{table}

As shown in Table~\ref{tab:series_data}, the mean $(O-C)$ residuals relative to ephemerides generated by JPL HORIZONS\footnote{JPL HORIZONS System, orbit solution \#69 (DE441/SB441-N16), \url{https://ssd.jpl.nasa.gov/horizons/}} range from $-0.21^{\prime\prime}$ to $+0.15^{\prime\prime}$ in right ascension ($\alpha\,\cos\delta$) and from $-0.06^{\prime\prime}$ to $+0.05^{\prime\prime}$ in declination ($\delta$). In several observation series, the absolute mean residuals in RA exceed those in Dec. This can be partly attributed to trailing along the direction of apparent motion, which was oriented predominantly along the RA axis. Specifically, for the series from site 089 on 18 September (obtained with 120-s exposures by RDS CCD technique), the noticeable variation in the angular velocity components during the exposure or inaccurate data of the predicted ephemeris may have caused slight trailing due to imperfect motion compensation by the observing method. However, the available data do not permit a definitive isolation of this effect. For the instruments utilized in this study, the asteroid's rapid apparent motion did not substantially degrade the overall astrometric accuracy. The mean astrometric precision, weighted by the number of observations in each series, was $0.16^{\prime\prime}$ in RA and $0.15^{\prime\prime}$ in Dec.

In total, the MPC database contains 3\,326 observations of asteroid 2025~FA22 obtained by 133 distinct stations. The overwhelming majority of these observations were gathered during the 2025 apparition, spanning from its discovery by Pan-STARRS on 3 March through 26 November 2025. Archival searches of Pan-STARRS data revealed nine precovery detections: five in 2012 and four in 2014. To assess the accuracy of the entire observational record, $(O-C)$ residuals in both equatorial coordinates ($\Delta\alpha\cos\delta$, $\Delta\delta$) and a coordinate system aligned with and orthogonal to the apparent motion vector (along-track, AT; cross-track, CT) were computed relative to the same orbital solution JPL \#69. The specific subset of observations and weighting scheme used in the JPL \#69 orbit determination are not published; the residuals presented here are therefore post-fit residuals of the full MPC astrometric record against the final released solution, without distinguishing observations that constrained the fit from those that did not. More than 95\% of the astrometric positions of 2025~FA22 were reduced against various releases of the \textit{Gaia} catalog (DR2: 36\%~\citep{Gaia+Collaboration+2018}; EDR3: 25\%~\citep{Gaia+Collaboration+2021}; DR3: 29\%) or the derived ATLAS-2 catalog~\citep{Tonry+2018} (6\%). Because the internal astrometric precision of \textit{Gaia} is orders of magnitude superior to that of ground-based observations, the catalog-induced systematic errors are negligible for them; hence, no star catalog debiasing~\citep{Chesley+2010, Eggl+2020} was applied. For subsequent statistical analysis, only observations reduced against \textit{Gaia} releases were retained. Observations from MPC codes 270 (Unistellar Network, Roving Observer) and C53 (NEOSSat, space observatory) were excluded, as the observer velocity vector for C53 is not currently reported to the MPC, precluding accurate topocentric AT/CT projection. The resulting filtered dataset consists of 3\,093 observations.

\begin{figure}[htbp]
    \centering
    \includegraphics[width=\linewidth]{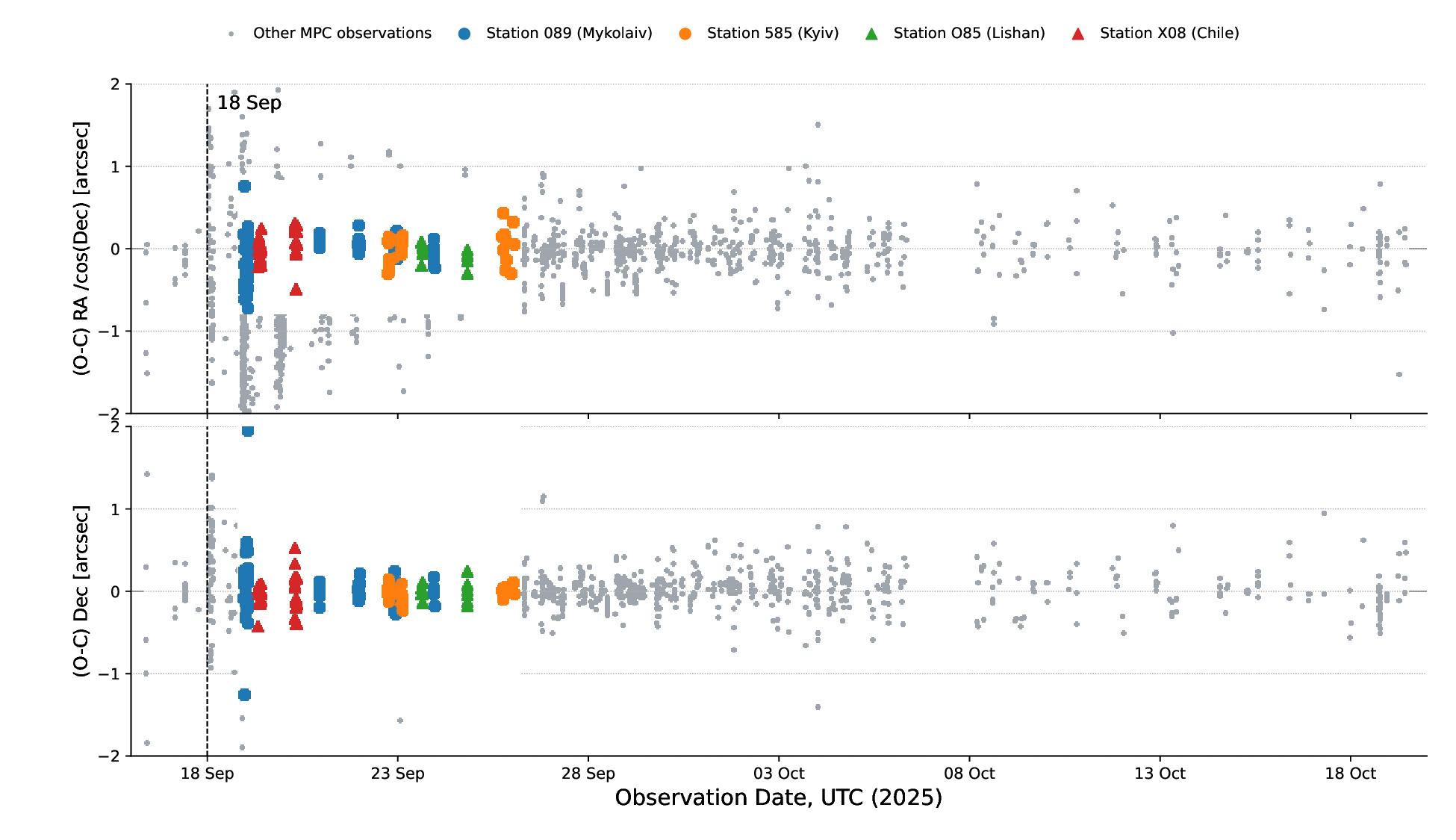}
    \caption{Astrometric $(O-C)$ residuals in right ascension ($\Delta\alpha\cos\delta$, top panel) and declination ($\Delta\delta$, bottom panel) for asteroid 2025~FA22 as a function of observation date (UTC) relative to JPL orbit solution \#69. Gray points represent the global MPC ground-based dataset; colored markers indicate our observations from Station 089 (blue circles; outlier positions are shown for reference as well), Station 585 (orange circles), Station O85 (green triangles), and Station X08 (red triangles). The vertical dashed line marks the close approach on 18 September 2025.}
    \label{fig:residuals_date}
\end{figure}

Figure~\ref{fig:residuals_date} displays the equatorial $(O-C)$ residuals as a function of observation date. The largest orbital deviations occur between 18 and 23 September, immediately following the closest approach, when the apparent angular speed dropped rapidly from $>150^{\prime\prime}/\mathrm{min}$ to $\sim 6^{\prime\prime}/\mathrm{min}$. The distribution of $(O-C)$ residuals during this interval exhibits a pronounced asymmetry related to the projection of the apparent velocity components. In equatorial coordinates, the tail of the $(O-C)_{\alpha}\cos\delta$ distribution extends primarily toward negative values, whereas $(O-C)_{\delta}$ displays a positive tail. This asymmetry is directly consistent with the signs of the respective velocity vector components. Our observations (highlighted with colored markers) show no significant systematic offset (except data on September 19) from the ephemeris and agree well with the core distribution of the MPC data.

\begin{figure}[htbp]
    \centering
    \includegraphics[width=\linewidth]{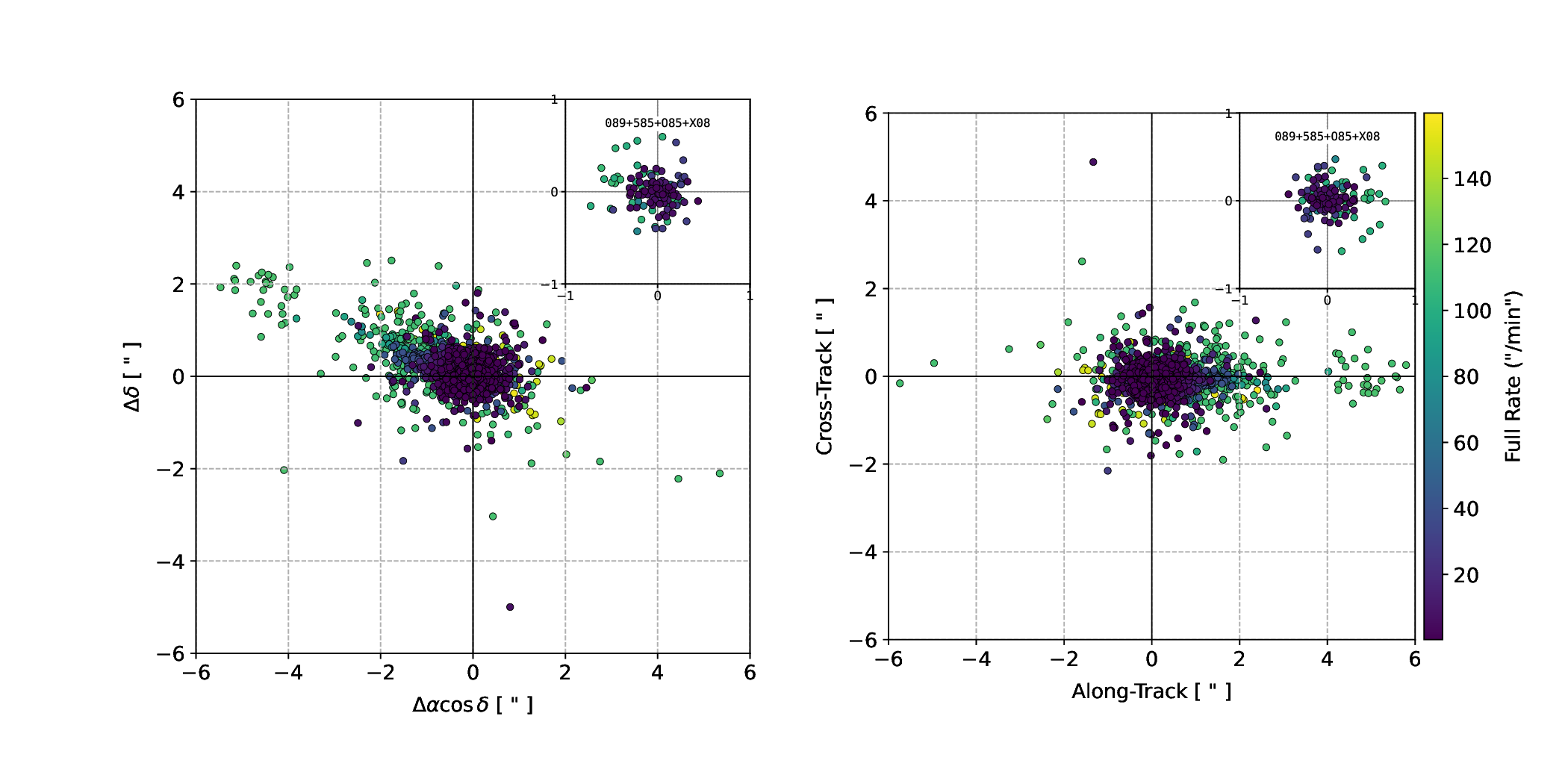}
    \caption{Comparison of $(O-C)$ residual distributions for asteroid 2025~FA22: equatorial residuals ($\Delta\delta$ vs. $\Delta\alpha\cos\delta$, left panel) and motion-decomposed residuals (cross-track vs. along-track, right panel). Individual measurements are color-coded by the apparent angular speed (in $^{\prime\prime}/\mathrm{min}$). The insets display our observations from stations 089, 585, O85, and X08 within a $[-1, +1]^{\prime\prime}$ window.}
    \label{fig:scatter_residuals}
\end{figure}

Decomposing the positional residuals into along-track (AT) and cross-track components isolates potential timing synchronization errors, as the cross-track (CT) component is entirely independent of epoch registration errors~\citep{Farnocchia+2022}. Figure~\ref{fig:scatter_residuals} compares the residual distributions in the equatorial ($\Delta\alpha\cos\delta$, $\Delta\delta$) and AT/CT projections. For the broader MPC dataset (excluding the observations presented herein), 95\% of the residuals satisfy $|O-C| < 1.6^{\prime\prime}$ in RA and $< 0.9^{\prime\prime}$ in Dec; this scatter is governed by a small fraction of outliers (mean and standard deviation of $-0.11 \pm 0.23^{\prime\prime}$ in $\alpha\cos\delta$ and $0.07 \pm 0.17^{\prime\prime}$ in $\delta$). The inset panels highlight our observations (089, 585, O85, X08): except for two declination outliers from station 089 at peak velocity (which lie outside the $\pm 1.0^{\prime\prime}$ inset window, and were excluded from analysis here), all our residuals remain within $|O-C| < 1.0^{\prime\prime}$, with the 95th percentile at $0.48^{\prime\prime}$ in RA and $0.45^{\prime\prime}$ in Dec (median and standard deviation: $-0.02 \pm 0.14^{\prime\prime}$ and $0.02 \pm 0.15^{\prime\prime}$, respectively). Furthermore, for our data, the scatter along and across the motion vector is nearly identical: $\mathrm{RMS}(\mathrm{AT}) = 0.26^{\prime\prime}$, $\mathrm{RMS}(\mathrm{CT}) = 0.24^{\prime\prime}$, with a mean ratio of $\mathrm{AT}/\mathrm{CT} \approx 1.1$. In contrast, for the overall MPC sample, this ratio reaches $\approx 5.7$ due to elongation along the apparent velocity vector (refer to Table~\ref{tab:tracklet_stats}), confirming the presence of timing offsets across numerous contributing stations.

\begin{table}[htbp]
\centering
\caption{Nightly Along-/Cross-Track Residual Statistics Across Apparent Velocity Regimes}
\label{tab:tracklet_stats}
\begin{tabular}{llcccccc}
\hline\hline
\noalign{\smallskip}
Date$^{*}$ & Stations$^{**}$ & Apparent Rate & \multicolumn{2}{c}{Along-Track ($^{\prime\prime}$)} & \multicolumn{2}{c}{Cross-Track ($^{\prime\prime}$)} & Ratio \\
\cline{4-5} \cline{6-7}
\noalign{\smallskip}
(2025-09) & & Range ($^{\prime\prime}$/min) & Mean & $1\sigma$ & Mean & $1\sigma$ & $\mathrm{RMS}_{\mathrm{AT}}/\mathrm{RMS}_{\mathrm{CT}}$ \\
\noalign{\smallskip}
\hline
\noalign{\smallskip}
17     & All      & 60 - 80        & $+0.13$ & 0.09 & $+0.04$ & 0.16 & 0.97 \\
18 (1) & All      & 120 - 160      & $+0.07$ & 0.56 & $-0.08$ & 0.23 & 2.33 \\
18 (2) & All      & 103 - 115      & $+0.67$ & 0.52 & $+0.01$ & 0.37 & 2.27 \\
18     & 089      & $\sim 104.0$   & $+0.18$ & 0.37 & $+0.07$ & 0.27 & 1.48 \\
19 (1) & All      & 62 - 102       & $+0.82$ & 0.37 & $-0.06$ & 0.13 & 5.71 \\
19 (2) & All      & 39 - 44        & $+0.30$ & 0.31 & $-0.09$ & 0.16 & 3.22 \\
19     & X08      & $\sim 71.0$    & $ 0.00$ & 0.09 & $+0.05$ & 0.14 & 0.60 \\
20     & All      & 18 - 38        & $+0.18$ & 0.17 & $-0.06$ & 0.12 & 2.07 \\
20     & 089, X08 & 18 - 30        & $-0.10$ & 0.13 & $-0.00$ & 0.19 & 0.83 \\
21     & All      & 10 - 18        & $+0.12$ & 0.18 & $-0.05$ & 0.11 & 1.94 \\
21     & 089      & $\sim 10.0$    & $-0.08$ & 0.09 & $-0.01$ & 0.10 & 1.23 \\
\noalign{\smallskip}
\hline
\end{tabular}
\begin{flushleft}
\footnotesize
$^{*}$ Selected nights with high apparent angular velocity are subdivided into velocity intervals.\\
$^{**}$ Data from our contributing stations (089, X08, 585) are excluded from the `All' network samples and tabulated separately.
\end{flushleft}
\end{table}

\begin{figure}[htbp]
    \centering
    \includegraphics[width=0.7\linewidth]{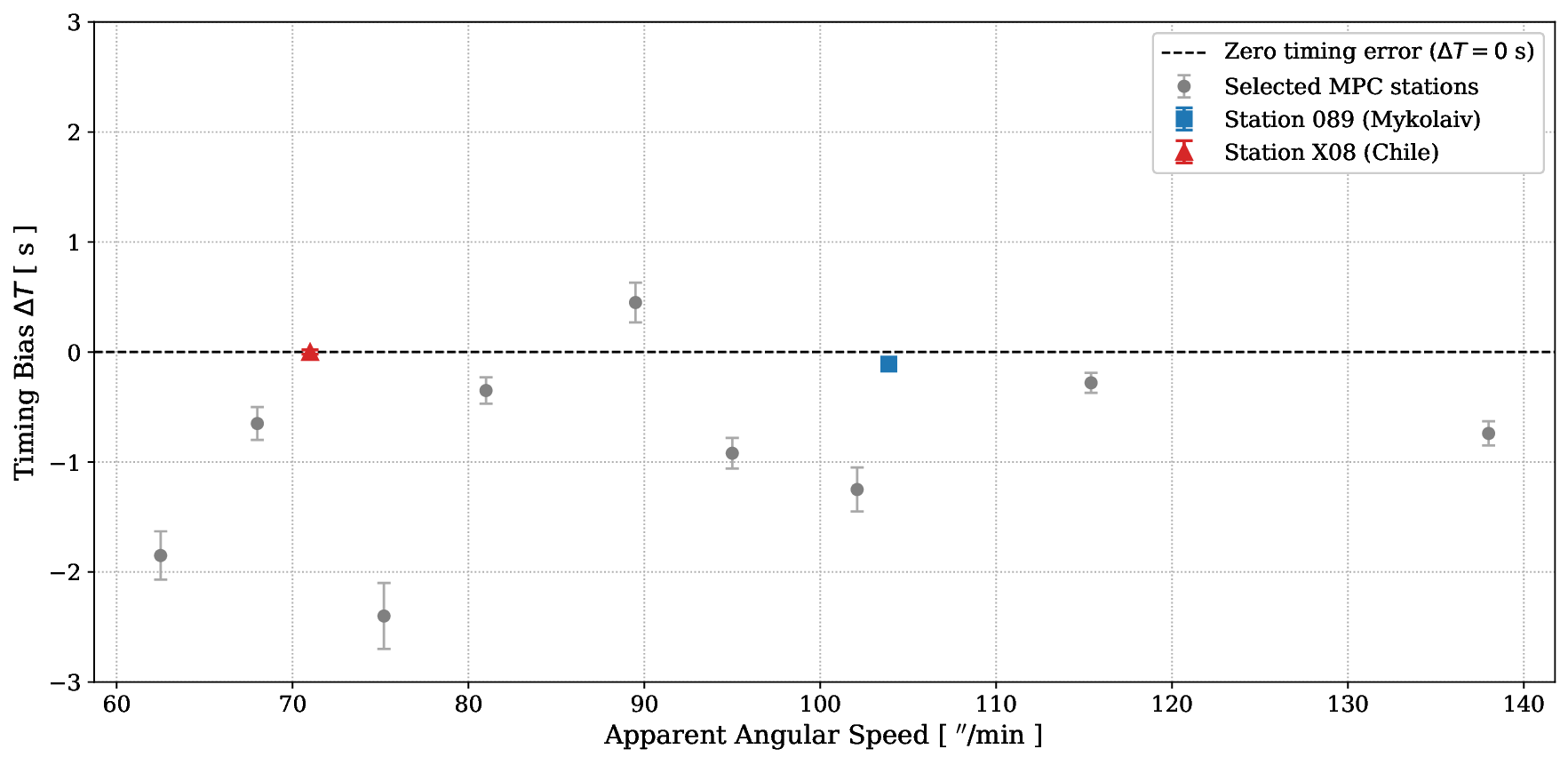} % or .eps
    \caption{Derived timing bias $\Delta T$ as a function of apparent angular speed for selected tracklets with rates $\ge 60^{\prime\prime}/\mathrm{min}$ ($n \ge 8$, $|\mathrm{mean} - \mathrm{median}| < 0.3\,\sigma_{\mathrm{AT}}$). Grey circles denote selected contributing MPC stations with $1\sigma$ timing uncertainties. Our observations are highlighted: Station 089 (Mykolaiv, blue square) and Station X08 (Chile, red triangle). The horizontal dashed line marks zero timing error ($\Delta T = 0\,\mathrm{s}$).}
    \label{fig:timing_vs_speed}
\end{figure}

However, the reliability of such timing error diagnostics depends strongly on the magnitude of the angular rate: at low velocities, the positional shift induced by a timing error becomes small and difficult to distinguish from other systematic sources, such as catalog biases, PSF centroiding limitations, and reduction model approximations. Defining the timing error $\Delta T$ as the discrepancy between the timestamp reported by the observer and the epoch at which the asteroid's ephemeris position matches the observed coordinates, it can be estimated as:
\begin{equation}
    \Delta T = -\frac{r_{\mathrm{AT}}}{\|\mathbf{v}\|}\,,
    \label{eq:timing_error}
\end{equation}
where $r_{\mathrm{AT}}$ is the AT residual and $\|\mathbf{v}\|$ is the apparent angular speed. To reduce random positional noise, observations from each station were grouped into nightly tracklets - defined as continuous sequences of positions from a single site with temporal separations between consecutive points not exceeding 0.4~days and containing at least 4 points. Timing offsets were computed for stations fulfilling the following criteria: tracklet size $n \ge 8$, absence of severe internal outliers ($|\mathrm{mean} - \mathrm{median}| < 0.3\,\sigma_{\mathrm{AT}}$), and apparent angular velocity $\mu \ge 60^{\prime\prime}/\mathrm{min}$. Across the selected tracklets, the timing offset $\Delta T$ spanned from $-2.6$ to $+0.5\text{ s}$ (a median magnitude of $0.35\text{ s}$). Derived timing biases are presented on the Figure~\ref{fig:timing_vs_speed}. Two tracklets from our own observations (089 and X08) satisfied these criteria, both yielding minimal timing offsets.

In agreement with findings from the 2019~XS timing campaign~\citep{Farnocchia+2022}, the timing offsets are predominantly negative (representing approximately 80\% of the cases). This systematic trend points to widespread hardware and software latencies across the observing network, including imperfect system clock synchronization, mechanical shutter transit lags, and software delays between timestamp generation and detector exposure. It should be noted that single-night tracklet timing estimates can also absorb AT ephemeris errors, which cannot be independently separated using single-station optical arc analysis alone.

\section{Conclusions}
\label{sect:conclusion}
Within the framework of the 7th IAWN observational campaign, astrometric follow-up observations of the near-Earth asteroid 2025~FA22 were conducted from four observing stations over eight nights between 18 and 25 September 2025. In total, 139 topocentric astrometric positions were obtained in the \textit{Gaia}~DR3 reference catalog frame. The observations spanned a broad range of topocentric angular rates - from $2.7^{\prime\prime}/\mathrm{min}$ to $103.9^{\prime\prime}/\mathrm{min}$ - using both conventional sidereal tracking mode and the RDS CCD technique.

The weighted mean astrometric precision of our observations, weighted by the number of positions per series, was $0.14^{\prime\prime}$ in RA ($\alpha\cos\delta$) and $0.15^{\prime\prime}$ in Dec ($\delta$). These values are lower than overall dispersion of the wider MPC dataset for this apparition ($0.23^{\prime\prime}$ in RA and $0.17^{\prime\prime}$ in Dec). For individual observational series, the mean residuals relative to the JPL HORIZONS ephemeris ranged from $-0.21^{\prime\prime}$ to $+0.15^{\prime\prime}$ in RA and from $-0.06^{\prime\prime}$ to $+0.05^{\prime\prime}$ in Dec.

The deployment of the RDS CCD technique on small-aperture telescopes (MPC codes 089 and O85) provided effective compensation for the asteroid's rapid topocentric motion (up to $103.9^{\prime\prime}/\mathrm{min}$) during long integration times ($60$--$120\,\mathrm{s}$). We demonstrated that no systematic rate-dependent trend across the bulk of series was revealed, though the highest-rate series shows an elevated RA residual possibly linked to imperfect RDS compensation due to ephemeris inaccuracy at that moment.

Decomposing the astrometric residuals into along-track (AT) and cross-track (CT) components revealed nearly isotropic scatter for our observations: $\mathrm{RMS}(\mathrm{AT}) = 0.26^{\prime\prime}$ and $\mathrm{RMS}(\mathrm{CT}) = 0.24^{\prime\prime}$ (a mean ratio of $\approx 1.1$). Consequently, in contrast to the broader MPC dataset - which exhibited an elongation ratio of $\approx 5.7$ along the motion vector - our data showed no valuable excess scatter in the AT direction.

For the highest-velocity tracklets ($>60^{\prime\prime}/\mathrm{min}$), timing biases were evaluated directly from the AT residuals. For the selected tracklets across the network, timing offsets ranged from approximately $-2.6\,\mathrm{s}$ to $+0.5\,\mathrm{s}$, with negative values strongly predominating ($\approx 80\%$). These findings highlights the feasibility of detecting uncalibrated sub-second timing offsets directly from astrometric observations of fast-moving NEAs. Nevertheless, because single-night (and single object) tracklet timing estimates can also absorb along-track ephemeris inaccuracies alongside measurement errors, a robust analysis requires statistical validation across a wider observational dataset.

Our results demonstrate that small-aperture telescopes ($30$--$50\,\mathrm{cm}$ in diameter) equipped with rotating platforms or high-speed CMOS detectors are capable of providing highly effective astrometric tracking of fast-moving NEAs. With appropriately chosen exposure parameters and observation techniques, such instruments achieve precision on par with the modern standards of contemporary ground-based optical astrometry.

\begin{acknowledgements}
This research has made use of data and/or services provided by the International Astronomical Union's Minor Planet Center.
\end{acknowledgements}

\label{lastpage}


\begin{thebibliography}{99}
%% you can type \apj for ApJ, \aap for A&A, \apss for Ap&SS, etc. Please consult
%% the macro chjaa.cls. You can also find them in aasguide.tex (AASTeX for ApJ, AJ, PASP)
%% Please follow the format of ChJAA's reference list

  
  \bibitem[Chesley et al.(2010)]{Chesley+2010} Chesley, S.~R., Baer, J., Monet, D.~G.\ 2010.\ Treatment of star catalog biases in asteroid astrometric observations.\ Icarus 210, 158–181. doi:10.1016/j.icarus.2010.06.003

  \bibitem[Eggl et al.(2020)]{Eggl+2020} Eggl, S., Farnocchia, D., Chamberlin, A.~B., Chesley, S.~R.\ 2020.\ Star catalog position and proper motion corrections in asteroid astrometry II: The Gaia era.\ Icarus 339. doi:10.1016/j.icarus.2019.113596
  
  \bibitem[Farnocchia and Chodas(2021)]{Farnocchia+Chodas+2021} Farnocchia, D., Chodas, P.~W.\ 2021.\ A Recipe for Estimating the Frequency of Asteroid Close Approaches to Earth.\ Research Notes of the American Astronomical Society 5. doi:10.3847/2515-5172/ac3519
    
  \bibitem[Farnocchia et al.(2022)]{Farnocchia+2022} Farnocchia, D. and 71 colleagues 2022.\ International Asteroid Warning Network Timing Campaign: 2019 XS.\ The Planetary Science Journal 3. doi:10.3847/PSJ/ac7224
  
  \bibitem[Gaia Collaboration et al.(2018)]{Gaia+Collaboration+2018} Gaia Collaboration and 199 colleagues 2018.\ Gaia Data Release 2. Summary of the contents and survey properties.\ Astronomy and Astrophysics 616. doi:10.1051/0004-6361/201833051
  
  \bibitem[Gaia Collaboration et al.(2021)]{Gaia+Collaboration+2021} Gaia Collaboration and 199 colleagues 2021.\ Gaia Early Data Release 3. Summary of the contents and survey properties.\ Astronomy and Astrophysics 649. doi:10.1051/0004-6361/202039657
  
  \bibitem[Gaia Collaboration et al.(2023)]{Gaia+Collaboration+2023} Gaia Collaboration and 199 colleagues 2023.\ Gaia Data Release 3. Summary of the content and survey properties.\ Astronomy and Astrophysics 674. doi:10.1051/0004-6361/202243940

  \bibitem[Pomazan et al.(2021)]{Pomazan+2021} Pomazan, A., Tang, Z.-H., Maigurova, N., Tang, K., Yu, Y., Mao, Y.-D.\ 2021.\ The research objectives and observational possibilities for fast moving near-Earth asteroids.\ Research in Astronomy and Astrophysics 21. doi:10.1088/1674-4527/21/7/175
  
  \bibitem[Sybiryakova et al.(2015)]{Sybiryakova+2015} Sybiryakova, Y.~S., Shulga, O.~V., Vovk, V.~S., Kulichenko, M.~O., Kozyryev, Y.~S.\ 2015.\ Positional observations of comets with a combined method.\ Kinematics and Physics of Celestial Bodies 31, 296–301. doi:10.3103/S0884591315060057
  
  \bibitem[Tonry et al.(2018)]{Tonry+2018} Tonry, J.~L. and 8 colleagues 2018.\ The ATLAS All-Sky Stellar Reference Catalog.\ The Astrophysical Journal 867. doi:10.3847/1538-4357/aae386

  
  


\end{thebibliography}
\end{document}